%% file: main.tex
\documentclass[final]{anthology-ch} 

\usepackage{booktabs}
\usepackage{tcolorbox}
\usepackage{graphicx}
\usepackage{textcomp}
\usepackage[table,dvipsnames]{xcolor}
\usepackage{subcaption}
\usepackage{placeins}

\tcbuselibrary{breakable}

\title{Composed Image Retrieval for Cultural Heritage Collections through Query Reformulation with Generative Multimodal Large Language Models} 

\author[1]{Fan Xu}[
  orcid=0009-0008-6246-267X
]
\author[1]{Yahanaa Mathansingh}[
  orcid=0000-0002-0453-2106
]
\author[1]{Luis A. Leiva}[
  orcid=0000-0002-5011-1847
]
 
\affiliation{1}{Department of Computer Science, University of Luxembourg, Esch-sur-Alzette, Luxembourg}

\keywords[eng]{composed image retrieval, query reformulation, multimodal large language models, cultural heritage collections, computational humanities}

\pubyear{2027}
\pubvolume{7}
\pagestart{544}
\pageend{568}
\paperorder{1}
\conferencename{Proceedings of Computational Humanities Research 2027}
\conferenceeditors{Evelyn Gius and Giovanni Colavizza and Kaspar Beelen}
\doi{10.63744/Tju00L5OBZYD}  
\customhead{}  

\NewDocumentCommand{\cbox}{O{} +m}{%
  \begin{tcolorbox}[
    breakable,
    colback=white,
    colframe=blue!15!white,
    halign=left,
    valign=center,
    center title,
    coltitle=black,
    fonttitle=\bfseries,
    title={#1}
  ]
    #2
  \end{tcolorbox}%
}

\begin{document}

\maketitle

\input{abstract}
\input{introduction}
\input{related_work}
\input{method}
\input{experiments}
\input{discussion}
\input{conclusion}
\input{acks}

\FloatBarrier

\printbibliography

\appendix
\input{prompts}
\input{ext_wordcloud}
\input{ext_examples}
\input{results_by_seed}

\end{document}

%% file: abstract.tex
\begin{abstract}
Composed Image Retrieval (CIR) aims to retrieve target images from an image gallery 
by combining a reference image with a textual modifier describing desired semantic changes. 
While recent CIR approaches operate primarily in a shared multimodal embedding space to perform CIR tasks, 
this paper empirically investigates a generative single-modality formulation for cultural heritage collections. 
Using a CIR benchmark designed for Galleries, Libraries, Archives, and Museums (GLAM) collections, 
we evaluate the effectiveness of our pipeline that converts reference images and textual modifiers 
into unified natural language descriptions via generative Multimodal Large Language Models (MLLMs). 
The generated descriptions are subsequently encoded by state-of-the-art retrieval models, such as OpenCLIP, 
to perform image retrieval against images in the collection.
In addition, we examine the role of structured collection metadata in improving retrieval performance. 
In particular, we incorporate auxiliary metadata fields, 
including hierarchical annotations of materials and object types, 
as complementary information to the MLLM generation process. 
Experimental results demonstrate that incorporating these metadata improves retrieval performance comparing with those of not using metadata
and that translating the metadata into English also increases performance in general. 
Our findings highlight the importance of metadata and hierarchical abstraction for multimodal retrieval in digital heritage collections and demonstrate the potential of generative CIR pipelines to support more feature-rich, researcher-directed exploration of GLAM collections.
To facilitate reproducibility and future research, 
we release our code at \url{https://github.com/StevenXuf/MLLMBasedCIR4GLAM}.
\end{abstract}

%% file: introduction.tex
\section{Introduction}
\label{sec:intro}

Institutions have digitized millions of cultural heritage data in Galleries, Libraries, Archives, and Museums (GLAM) collections
and have made them accessible through platforms such as Europeana.\footnote{\url{https://www.europeana.eu/en}}
Retrieval interfaces for these collections, however, still rely largely on keyword search over curator-written metadata 
or visual similarity search from a reference image. 
Both paradigms are limited when a user wishes to express a targeted modification of an example object, 
such as ``this cup, but made of porcelain'' or ``change this garment to a skirt''. 
Queries of this form require reasoning jointly over visual content and semantic changes, 
a setting addressed by Composed Image Retrieval (CIR)~\cite{vo2019composing}.

CIR is capable of supporting a kind of reasoning that recurs across object-based humanities research: 
comparing artifacts along dimensions such as material, typology, technique, or period, rather than by surface visual similarity alone. 
A curator tracing how a garment type recurs across materials, 
or a researcher studying the technical migration of a decorative motif from bronze to porcelain, 
is implicitly posing a composed query: 
``this object, but in a different material'' 
or ``the same typology expressed in a different medium''. 
Conventional retrieval interfaces do not support this kind of query directly, 
since image similarity search cannot express the intended change, 
and metadata search requires the researcher to already know the controlled-vocabulary term for what they are looking for. 
CIR offers a third mode: retrieval anchored in an example image but steered by an explicit, human-readable statement of change. 
Extending CIR to the humanities is therefore not only a domain-transfer exercise for a computer-vision task, 
but a step toward tools that support this kind of comparative, object-based inquiry directly.

A CIR query combines a reference image with a textual modifier describing a desired transformation.
To perform the task, the system retrieves the image that satisfies the modification while remaining faithful to the reference. 
Early supervised approaches learned dedicated fusion architectures from annotated triplets~\cite{vo2019composing,baldrati2022combiner}. 
More recent work has explored zero-shot CIR, in which pretrained vision-language models are used without task-specific training. 
A particularly relevant direction is the vision-by-language paradigm, in which a multimodal model reformulates the composed query into natural language and a frozen retrieval model performs text-to-image retrieval~\cite{karthik2023cirevl,yang2024ldre}.

Despite this progress, existing zero-shot CIR methods have been developed primarily for fashion or generic natural-image benchmarks such as FashionIQ~\cite{wu2021fashioniq} and CIRR~\cite{liu2021cirr}. 
Cultural heritage collections differ substantially from these domains, 
as object identity is often defined through controlled vocabularies and hierarchical taxonomies 
rather than surface appearance alone. 
The EUFCC-340K~\cite{eufcc340k} dataset introduces structured metadata for GLAM collections 
based on the Getty Art \& Architecture Thesaurus (AAT), \footnote{\url{https://www.getty.edu/research/tools/vocabularies/aat/}}
and EUFCC-CIR~\cite{glam} derives composed retrieval triplets from these annotations.
Prior zero-shot CIR pipelines, however, do not explicitly exploit this metadata during query reformulation.

In this work, we investigate whether generative Multimodal Large Language Models (MLLMs) 
can improve CIR for GLAM collections by converting a reference image and a textual modifier into a target-oriented description, 
and by conditioning this generation on the structured collection metadata. 
Our method is completely training-free and divided into two stages: 
a pretrained MLLM first generates the query description, 
and then a frozen retrieval model performs retrieval. 
We further study two factors that are particularly relevant for retrieval performance on GLAM collections: 
(i)~metadata translation from Catalan to English 
and (ii)~hierarchical abstraction of materials and object types. 
Our contributions are as follows:
\begin{itemize}
    \item We propose a caption-mediated, training-free CIR pipeline for cultural heritage collections 
    that uses an MLLM to reformulate queries, reducing the computational burden for humanities research.
    \item We show that generating descriptions conditioned on the full hierarchical labels from structured metadata improves
    aggregate retrieval performance on a public GLAM dataset, 
    highlighting the value of metadata and hierarchical abstraction for CIR in digital heritage collections.
    \item We show that translating the metadata into English generally improves retrieval performance, particularly on the out-of-distribution split,
    suggesting better alignment between English metadata and the generation-based CIR pipeline.
\end{itemize}

%% file: related_work.tex
\section{Related Work}
\label{sec:related-work}

\subsection{Composed Image Retrieval}
\label{sec:rw-cir}

CIR was first formalized by Vo et al.~\cite{vo2019composing} 
as the task of retrieving a target image from a gallery given a reference image and a textual modification. 
This formulation combines the specificity of visual examples with the flexibility of language, 
allowing users to express only the desired semantic change rather than describe the target from scratch. 

Supervised CIR methods learn dedicated fusion mechanisms from annotated triplets. 
Combiner~\cite{baldrati2022combiner} applies a lightweight network over frozen CLIP image and text features 
and optimizes the fused query representation contrastively against the target image. 
CompoDiff~\cite{gu2024compodiff} adopts a generative formulation, 
using a latent diffusion model to synthesize target embeddings 
conditioned on the reference image and modification text, 
supported by a large synthetic triplet corpus. 
Although effective on established benchmarks, 
these approaches depend on task-specific triplet supervision and domain-relevant training data, 
which limits their applicability to cultural heritage collections 
where large-scale annotated CIR data are scarce.

Zero-shot CIR avoids triplet-specific supervision by leveraging pretrained vision-language models. 
One line of work trains only a lightweight image-to-token projection while keeping the retrieval backbone frozen. 
Pic2Word~\cite{pic2word} and SEARLE~\cite{baldrati2023searle}, inspired by Textual Inversion~\cite{gal2023textualinversion}, 
represent reference images as pseudo-word tokens. 
On the other hand, iSEARLE~\cite{agnolucci2024isearle} improves training efficiency, 
while LinCIR~\cite{gu2023lincir} learns the projection from text alone. 
Context-I2W~\cite{tang2024contexti2w} and Denoise-I2W~\cite{tang2024denoisei2w} 
further make pseudo-words modification-aware, 
and MagicLens~\cite{zhang2024magiclens} exploits automatically mined web supervision.

A fully training-free alternative converts the multimodal query into text and applies an unchanged retrieval model. 
CIReVL~\cite{karthik2023cirevl} established this paradigm, followed by LDRE~\cite{yang2024ldre}, Reason-before-Retrieve~\cite{tang2024reasonbeforeretrieve}, chain-of-thought prompting~\cite{wei2022cot}, CoTMR~\cite{sun2025cotmr}, WeiMoCIR~\cite{wu2024weimocir}, PrediCIR~\cite{tang2025predicir}, and ImageScope~\cite{luo2025imagescope}. 
The pseudo-fusion study~\cite{pefuse} further identifies MLLM-based query-to-caption conversion 
as a particularly effective strategy. 
Following this direction, our method performs caption-mediated retrieval 
while additionally conditioning generation on structured GLAM metadata, 
which is not considered by prior approaches.

\subsection{Vision-Language Models and Multimodal Large Language Models}
\label{sec:backbone}

Recent pretrained multimodal models provide a practical foundation for generative CIR. 
BLIP-2~\cite{li2023blip2} showed that a frozen image encoder and a frozen large language model 
can be connected through a lightweight querying module, 
substantially reducing the cost of vision-language alignment. 
InstructBLIP~\cite{dai2023instructblip} and LLaVA~\cite{liu2023llava} 
further demonstrated that multimodal instruction tuning enables flexible responses to open-ended visual prompts, 
while GPT-4~\cite{openai2023gpt4}, MiniGPT-4~\cite{zhu2024minigpt4}, and CogVLM~\cite{wang2023cogvlm} 
demonstrated strong visual and descriptive capabilities. 
Meanwhile, Qwen~\cite{bai2025qwen25vl} models have demonstrated strong performance 
on multimodal understanding and generation tasks.

CLIP~\cite{radford2021clip} performs retrieval in a shared vision-language embedding space. 
OpenCLIP~\cite{cherti2023openclip} provides fully open, reproducible checkpoints 
across multiple model scales and pretraining corpora. 
These architectures build on Transformer-based components~\cite{dosovitskiy2021vit} 
employing attention mechanism~\cite{vaswani2017attention}.
Previous work \cite{poster_alignment} investigated cross-modal alignment between poster images and non-English newspaper articles, showing that translating non-English textual content into English improves retrieval performance. Our work also demonstrates that English translation enhances CIR performance in general.
Dedicated multilingual models such as NLLB-CLIP~\cite{visheratin2023nllbclip} address CLIP's English-centric limitation 
by aligning the image encoder with the multilingual NLLB-200 text encoder, enabling retrieval across more than two hundred languages. 
Nevertheless, multilingual training data remain unevenly distributed. 
This motivates our evaluation of whether translating GLAM metadata 
from a less commonly used language into English 
before MLLM-based reformulation can improve retrieval performance.

\subsection{Cultural Heritage Collections for Composed Image Retrieval}
\label{sec:rw-glam}

Most existing CIR benchmarks focus on fashion or everyday photography 
rather than cultural heritage collections. 
For example, FashionIQ~\cite{wu2021fashioniq} pairs garment images with short, human-written relative captions 
and remains a standard benchmark for fine-grained, single-domain attribute modification. 
CIRR~\cite{liu2021cirr} extends CIR to open-domain natural images with human-annotated modification text. 
GeneCIS~\cite{vaze2023genecis} evaluates retrieval under varying similarity conditions rather than assuming a single fixed notion of the desired target, while CIRCO~\cite{baldrati2023searle} provides multiple ground-truth targets per query. 
However, these benchmarks were not designed for cultural heritage collections and do not incorporate the structured, multi-faceted taxonomies characteristic of GLAM metadata.

EUFCC-340K~\cite{eufcc340k} addresses this gap as a large-scale dataset specifically designed for GLAM collections. 
It organizes annotations along four complementary facets, including materials, object types, disciplines, and subjects, derived from the AAT. 
Building on EUFCC-340K, EUFCC-CIR~\cite{glam} comprises approximately 180K composed-retrieval triplets constructed from catalogued objects and their attributes. 
Its baseline directly combines image and text embeddings without a generative reformulation stage, using Pic2Word~\cite{pic2word} as a trained comparison alongside two template-based zero-shot baselines. 
Contrary to the diversity of EUFCC-CIR, other cultural heritage CIR datasets designed for specific domains include CIRThan~\cite{thangka}, 
which focuses on Thangka image retrieval using sketches plus hierarchical textual descriptions at varying levels of detail, 
and VietFashion~\cite{vietfashion}, another sketch-text CIR benchmark for cultural outfits.
To the best of our knowledge, our work is the first to evaluate a training-free, 
MLLM-based query reformulation pipeline that explicitly incorporates hierarchical cultural heritage metadata during generation for CIR.

%% file: method.tex
\section{Methodology}
\label{sec:method}

\begin{figure}[!ht]
    \centering
    \includegraphics[width=\textwidth,keepaspectratio=true]{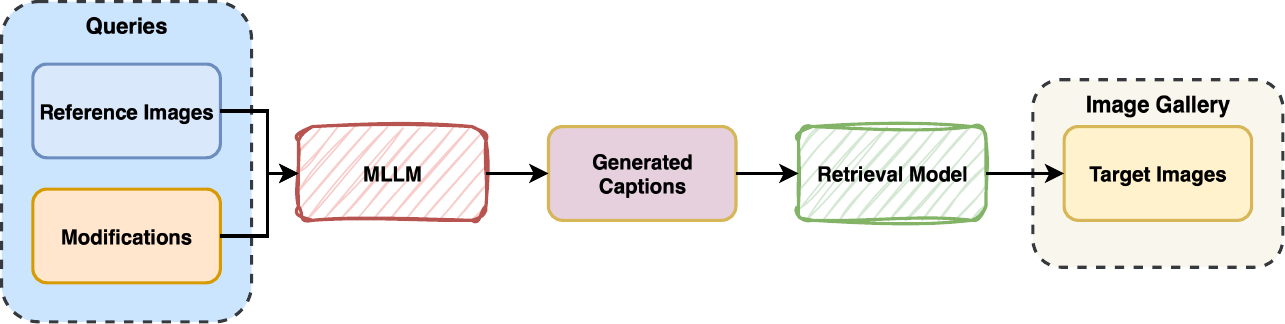}
    \caption{Overview of the MLLM-based Composed Image Retrieval pipeline. 
    A composed query, consisting of a reference image and textual modifier, 
    is converted by an MLLM into a single textual description. 
    A retrieval model embeds the MLLM-generated caption and gallery images in a shared embedding space.
    Target images are ranked according to the cosine similarity between the text and gallery-image representations.}
    \label{fig:pipeline}
\end{figure}

We study CIR in the GLAM domain. 
Each CIR sample consists of a reference image, a textual modifier, 
and one or more ground-truth target images. 
The reference image and modifier jointly form the composed query 
used to retrieve relevant targets from an image gallery. 
Rather than training a task-specific CIR model, 
we leverage pretrained models in a fully training-free pipeline.
Specifically, we use an MLLM to reformulate the composed query 
into a unified natural language description conditioned 
on both the reference image and its corresponding modifier. 
This textual representation can then be directly encoded by an existing cross-modal retrieval model 
and matched against gallery images. 
In this way, the original multimodal query is transformed into an interpretable, 
single-modality representation suitable for standard text-to-image retrieval.
The proposed framework is modular, since both the MLLM used for query reformulation 
and the retrieval backbone can be replaced in a plug-and-play manner 
without modifying the overall pipeline. 
An overview of our approach is shown in \autoref{fig:pipeline}.

\subsection{Task Formulation}

Unlike conventional text-to-image retrieval, a CIR
query specifies its intent jointly through a reference image and a textual modifier. 
Formally, let
\(
\mathcal{G}=\{I_j\}_{j=1}^{N}
\)
denote an image gallery. 
A query is a pair
\(q_i=(I_i^{r},m_i), i=1, \dots, Q\), 
where \(I_i^{r}\) is a reference image 
and \(m_i\) is a natural-language instruction describing the desired visual change. 
The aim is to rank the gallery images such that the target image \(I_i^{t}\in\mathcal{G}\), 
which preserves the relevant content of \(I_i^{r}\) 
while satisfying \(m_i\), appears as highly as possible:
\begin{equation}
    f(I_i^{r},m_i,\mathcal{G})
    = \operatornamewithlimits{argsort}_{I_j^t\in\mathcal{G}}
      s(q_i,I_j^t),
    \label{eq:cir_task}
\end{equation}
where \(s(q_i,I_j^t)\) is the similarity score between the query and gallery images
and \texttt{argsort} is the sorting operator that ranks the scores by descending order. 

\subsection{MLLM-based Retrieval Pipeline}

In order to leverage pretrained retrieval models \(\psi(\cdot)\),
the composed query \(q_i\) needs to be converted to text \(\hat{c}_i\) for \(\psi(\cdot)\).
MLLMs are used to generate target descriptions conditioned on the query, 
which separates semantic composition from cross-modal retrieval. 
Conditioned on both the reference image \(I_i^{r}\) and
modifier \(m_i\), an MLLM generates textual descriptions \(\hat{c}_i\) (in English) 
that verbalize the intended target rather than merely describing the reference image:
\begin{equation}
    \hat{c}_i
    = \operatorname{MLLM}(I_i^{r},m_i,p),
    \qquad i\in\{1,\ldots,Q\},
    \label{eq:caption_generation}
\end{equation}
where \(p\) is the prompt used for the MLLM.
The generation prompt instructs the MLLM to retain visual properties not altered by the modifier, 
apply every requested change, and avoid explanations or unsupported details. 
For details of the prompts, see \autoref{app:prompts}.
This intermediate caption provides an interpretable
representation of the composed query and converts CIR into text-to-image retrieval task.

Second, we use a pretrained retrieval model to encode both generated text and gallery images. 
Gallery image representations are computed once and cached:
\begin{equation}
    \mathbf{v}_j
    = \frac{\psi(I_j^t)}{\lVert \psi(I_j^t)\rVert_2},
    \qquad j\in\{1,\ldots,N\}.
    \label{eq:image_embedding}
\end{equation}
For each query, the generated caption is encoded and $\ell_2$-normalized as
\begin{equation}
    \mathbf{z}_i
    = \frac{\psi(\hat{c}_i)}{\lVert \psi(\hat{c}_i)\rVert_2},
    \qquad i\in\{1,\ldots,Q\}.
    \label{eq:text_embedding}
\end{equation}
We then assign each gallery image \(I_j^t\) the cosine similarity~\cite{xu2026multimodalalignment} with respect to the MLLM-generated description \(\hat{c}_i\) conditioned on the composed query \(q_i\):
\begin{equation}
    s(q_i,I_j^t)
    =
    \cos(\mathbf{z}_i,\mathbf{v}_j)
    = 
    \frac{\psi(\hat{c}_i)\psi(I_j^t)}{\lVert \psi(\hat{c}_i) \rVert_2 \lVert \psi(I_j^t)\rVert_2}.
    \label{eq:cosine}
\end{equation}
Images are returned in descending order of this score (higher is better). 
No model parameters are updated on the dataset, 
since the MLLM and the retrieval model serve only as pretrained inference components. 
This design therefore tests whether explicit language-based composition 
can bridge instructional queries and culturally specific visual collections 
without task-specific training.

\subsection{Performance Evaluation}

To evaluate the effectiveness of the inference-only pipeline,
and in line with related work~\cite{glam}, 
retrieval is evaluated using Recall at rank \(K\) (Recall@\(K\)). 
Recall measures the fraction of relevant instances that were retrieved.
For \(Q\) queries,
let \(\pi_i^{K}\) be the set of the top-\(K\) retrieved images from the same image gallery \(\mathcal{G}\) and
\(\mathcal{T}_i\) the valid target set for the current query \(i\). 
We use \(\lvert \cdot \rvert\) to denote the size of a set.
We compute
\begin{equation}
    \mathrm{Recall@}K
    = \frac{1}{Q}\sum_{i=1}^{Q}\frac{
      \lvert\pi_i^{K}\cap\mathcal{T}_i\rvert}{\lvert\mathcal{T}_i\rvert},
    \label{eq:recall}
\end{equation}
which is the average fraction of relevant targets retrieved across all the queries.
This definition supports both single- and multiple-target queries. 
In this paper, we use a public GLAM collection 
to evaluate CIR performance on in-distribution
(\texttt{test\_id}) and out-of-distribution (\texttt{test\_ood}) test splits.
Results are reported separately for \texttt{test\_id} and \texttt{test\_ood} 
to distinguish performance on familiar collection characteristics from generalization to distribution-shifted examples.
Following the protocol in prior work, we report Recall (in \%) at \{1, 5, 10, 50\}, respectively.

%% file: experiments.tex
\section{Experiments}
\label{sec:experiments}

We first describe the EUFCC-CIR dataset, 
followed by the pretrained models used in our pipeline, and then present the experimental results.

\subsection{Dataset}
\label{sec:dataset}

Due to the broad coverage of EUFCC-CIR~\cite{glam} in Digital Humanities, 
we evaluate on this benchmark designed for cultural heritage collections, 
which is built on top of the EUFCC-340K~\cite{eufcc340k} dataset.
Specifically, EUFCC-340K contains more than 340K annotated images 
collected from the Europeana portal, spanning hundreds of European cultural institutions.
The dataset organizes metadata into four facets: materials, object types, disciplines, and subjects.
The hierarchical metadata structure in EUFCC-340K directly enables EUFCC-CIR, 
since the modifiers are built upon these hierarchical attributes 
simply by replacing one attribute with another.
EUFCC-CIR therefore provides a benchmark for CIR in cultural heritage collections.
The dataset generation process identifies images sharing similar object types but different materials,
or similar materials but different object types.
For example, ``\texttt{porcelain and ceramic}'',
``\texttt{cup and glass}'', and
``\texttt{bronze and silver}'',
all come from the AAT hierarchy (see \autoref{sec:intro}) inherited from EUFCC-340K.
While EUFCC-340K provides semantic structure,
EUFCC-CIR converts that structure into retrieval transformations.
We use both the \texttt{test\_id} and \texttt{test\_ood} splits from the EUFCC-CIR dataset.
\texttt{test\_id} split measures performance on familiar or representative data, while \texttt{test\_ood} split measures generalization under a domain shift, 
especially a shift associated with different collection providers.
The training and validation splits from the dataset are not considered, 
since our method is training-free.

\subsection{Metadata}
\label{sec:metadata}

The metadata of materials and object types in the EUFCC-CIR dataset are in Catalan instead of English,\footnote{Apparently, the full dataset was compiled in Catalan 
and only the textual modifiers were translated into English using an automatic translation service.} 
which might affect retrieval performance.
Catalan is a Western Romance language 
linguistically related to both Occitan and other Ibero-Romance languages~\cite{standardcatalan}
that is spoken primarily in Catalonia, Valencia, the Balearic Islands, Andorra, 
and parts of southern France and Sardinia~\cite{coexist}.
Since modern MLLMs support multilingualism,
we decided to explore the effects of using 
both the original Catalan metadata and its English translation 
for English description generation.

An example of the EUFCC-CIR dataset is shown in \autoref{tab:glam_example}.
In the example, ``\texttt{ID1}'' and ``\texttt{ID2}'' are the reference image ID 
and corresponding ground-truth image ID(s) (there can be multiple ground-truth targets).
``\texttt{Materials\_1}'' and ``\texttt{ObjectTypes\_1}'' 
are the attribute metadata for the reference image in the dataset, 
for both of which the multi-label structure is delineated by ``\$'', 
while the hierarchical structure is delineated by ``|'' for both materials and object types.
For example, given multiple hierarchical labels for materials as follows:
\begin{quote}
    \textit{Animal material | processed animal material | leather | suede \$ paper | cardboard | cardstock \$ metal | non-ferreous metal | silver}
\end{quote}
``\texttt{Animal material | processed animal material | leather | suede}'' is the first hierarchical labels, ``\texttt{paper | cardboard | cardstock}'' is the second hierarchical labels, and  ``\texttt{metal | non-ferreous metal | silver}'' is the third hierarchical labels, where the labels are becoming more specific from high-level abstraction to fine-grained labels (e.g., from ``\texttt{metal}'' to ``\texttt{silver}'').
We refer the first label of the first hierarchy as \textit{the first hierarchical label}, i.e., ``\texttt{Animal material}'' is the first hierarchical label for the given example.
Empty or more than one hierarchical label is possible for both fields in the dataset.
``\texttt{Partition}'' is the dataset split, and
we use \texttt{test\_id} and \texttt{test\_ood} splits from the EUFCC-CIR dataset to evaluate CIR performance.
``\texttt{Query}'' is the textual modifier, which basically asks to change the materials (or object types) of the reference to other materials (or object types).

\begin{table}[!ht]
    \centering
    \begin{tabular}{ll}
        \toprule
        \textbf{Field} & \textbf{Value} \\
        \midrule
        ID1 & \texttt{art\_001480} \\
        ID2 & \texttt{ceramic\_011219} \\
        Materials\_1 & argila | ceràmica \$ argila \\
        ObjectTypes\_1 & ceràmica \\
        Partition & \texttt{test\_id} \\
        Query & \textit{change ceramic for brick} \\
        \bottomrule
    \end{tabular}
    \caption{An example of the CIR sample, consisting a reference image, a textual modifier, and its ground-truth target, from the EUFCC-CIR dataset.
    Note that the modifier (query) should be ``\textit{change ceramic to brick}'' for grammatical correctness.
    }
    \label{tab:glam_example}
\end{table}

\begin{figure}[!ht]
    \centering
    \begin{subfigure}[t]{0.32\textwidth}
        \centering
        \includegraphics[width=\linewidth]{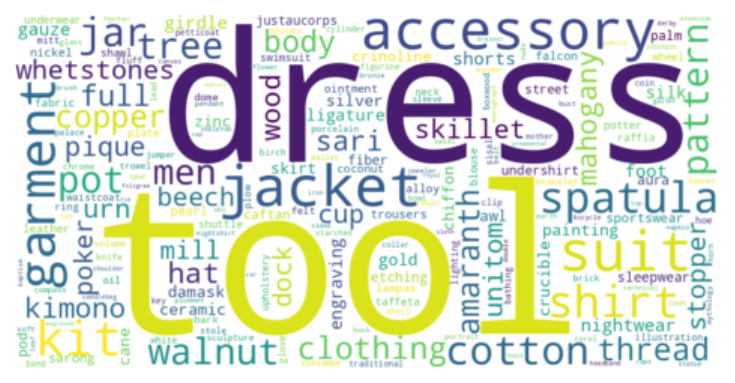}
        \caption{Modifiers (in English).}
        \label{fig:cloud_modifier_id}
    \end{subfigure}
    \hfill
    \begin{subfigure}[t]{0.32\textwidth}
        \centering
        \includegraphics[width=\linewidth]{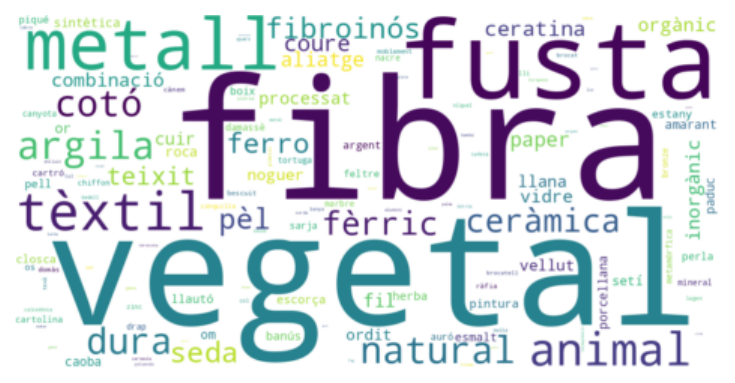}
        \caption{Materials (in Catalan).}
        \label{fig:cloud_mat_id}
    \end{subfigure}
    \hfill
    \begin{subfigure}[t]{0.32\textwidth}
        \centering
        \includegraphics[width=\linewidth]{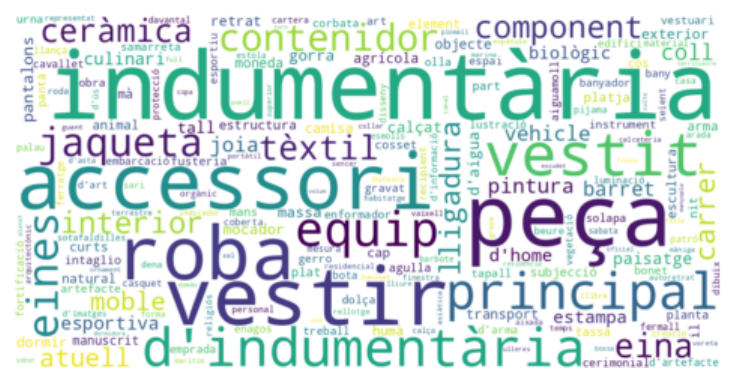}
        \caption{Object types (in Catalan).}
        \label{fig:cloud_obj_id}
    \end{subfigure}
    \caption{Word cloud of varying original textual information in  \texttt{test\_id} split.}
    \label{fig:cloud_glam_test_id}
\end{figure}

\begin{figure}[!ht]
    \centering
    \begin{subfigure}[t]{0.32\textwidth}
        \centering
        \includegraphics[width=\linewidth]{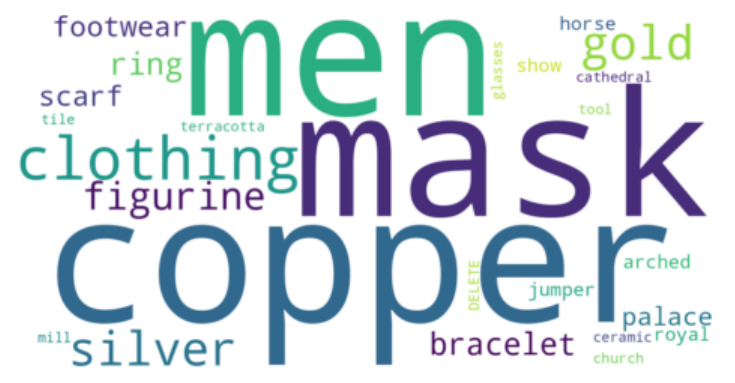}
        \caption{Modifiers (in English).}
        \label{fig:cloud_modifier_ood}
    \end{subfigure}
    \hfill
    \begin{subfigure}[t]{0.32\textwidth}
        \centering
        \includegraphics[width=\linewidth]{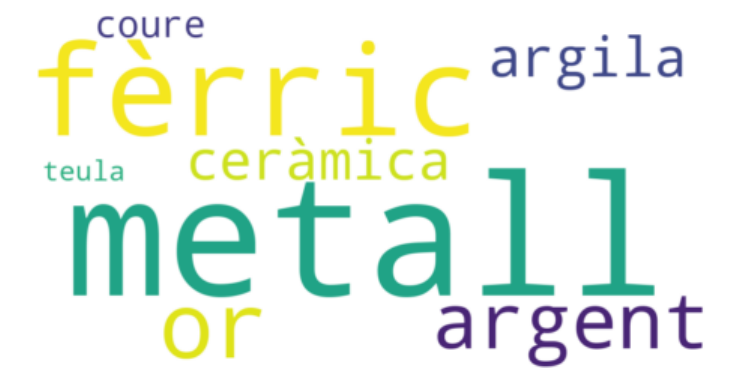}
        \caption{Materials (in Catalan).}
        \label{fig:cloud_mat_ood}
    \end{subfigure}
    \hfill
    \begin{subfigure}[t]{0.32\textwidth}
        \centering
        \includegraphics[width=\linewidth]{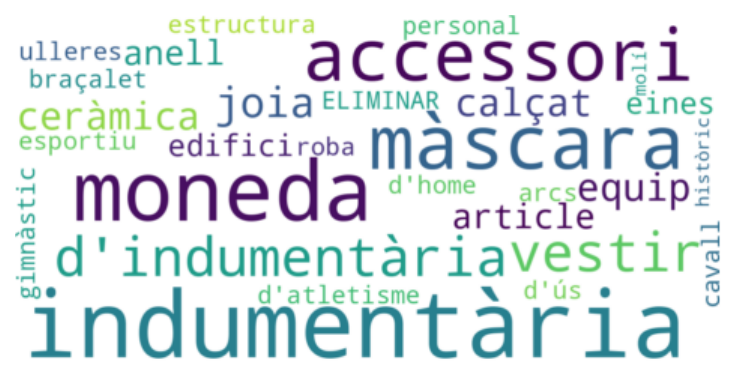}
        \caption{Object types (in Catalan).}
        \label{fig:cloud_obj_ood}
    \end{subfigure}
    \caption{Word cloud of varying original textual information in \texttt{test\_ood} split.}
    \label{fig:cloud_glam_test_ood}
\end{figure}

We replace the typo ``\texttt{for}'' with ``\texttt{to}'' in the text modifiers, 
where present, for consistency.
We omit some fields from the original dataset, 
including ``\texttt{Materials\_2}'' and ``\texttt{ObjectTypes\_2}'' for ground-truth images, 
as using those would leak information about the target images.
To profile the keywords of materials and object types for reference images, 
we plot word clouds for \texttt{test\_id} split in \autoref{fig:cloud_glam_test_id} and \texttt{test\_ood} split in \autoref{fig:cloud_glam_test_ood}, respectively.
We observe that modifiers in \texttt{test\_id} frequently concern object types, 
whereas those in \texttt{test\_ood} more frequently concern materials.

To pre-process the CIR triplets from the dataset, 
we removed the triplets that have either missing reference images or missing ground-truth images.
After ensuring that all triplets exist, we further remove duplicates:
If both the reference images and the ground-truth targets are the same, 
we deem them as duplicates and only keep the first occurrence.
We show the statistics of the two query splits in \autoref{tab:query_statistics} 
and their corresponding gallery sizes in \autoref{tab:target_statistics} 
before and after pre-processing, respectively.

\begin{table}[!ht]
    \centering
    \begin{tabular}{lrr}
    \toprule
        &  \textbf{Test\_id} & \textbf{Test\_ood} \\
    \midrule
         \textbf{Provided}&2,559&88  \\
         \textbf{Valid}&1,429&81  \\
    \bottomrule
    \end{tabular}
    \caption{Number of queries for both splits before data pre-processing (denoted as provided) and after removing missing samples and  duplicates (denoted as valid).}
    \label{tab:query_statistics}
\end{table}

\begin{table}[!ht]
    \centering
    \begin{tabular}{lrr}
    \toprule
        &\textbf{Test\_id} & \textbf{Test\_ood} \\
    \midrule
         \textbf{Provided}&2,631&22,373 \\
         \textbf{Valid}&2,363&22,373  \\
    \bottomrule
    \end{tabular}
    \caption{Number of images in the corresponding gallery for both splits before data pre-processing (denoted as provided) and after removing missing images and duplicates (denoted as valid).}
    \label{tab:target_statistics}
\end{table}

\begin{figure}[!htbp]
    \centering
    \includegraphics[width=0.85\linewidth,keepaspectratio=true]{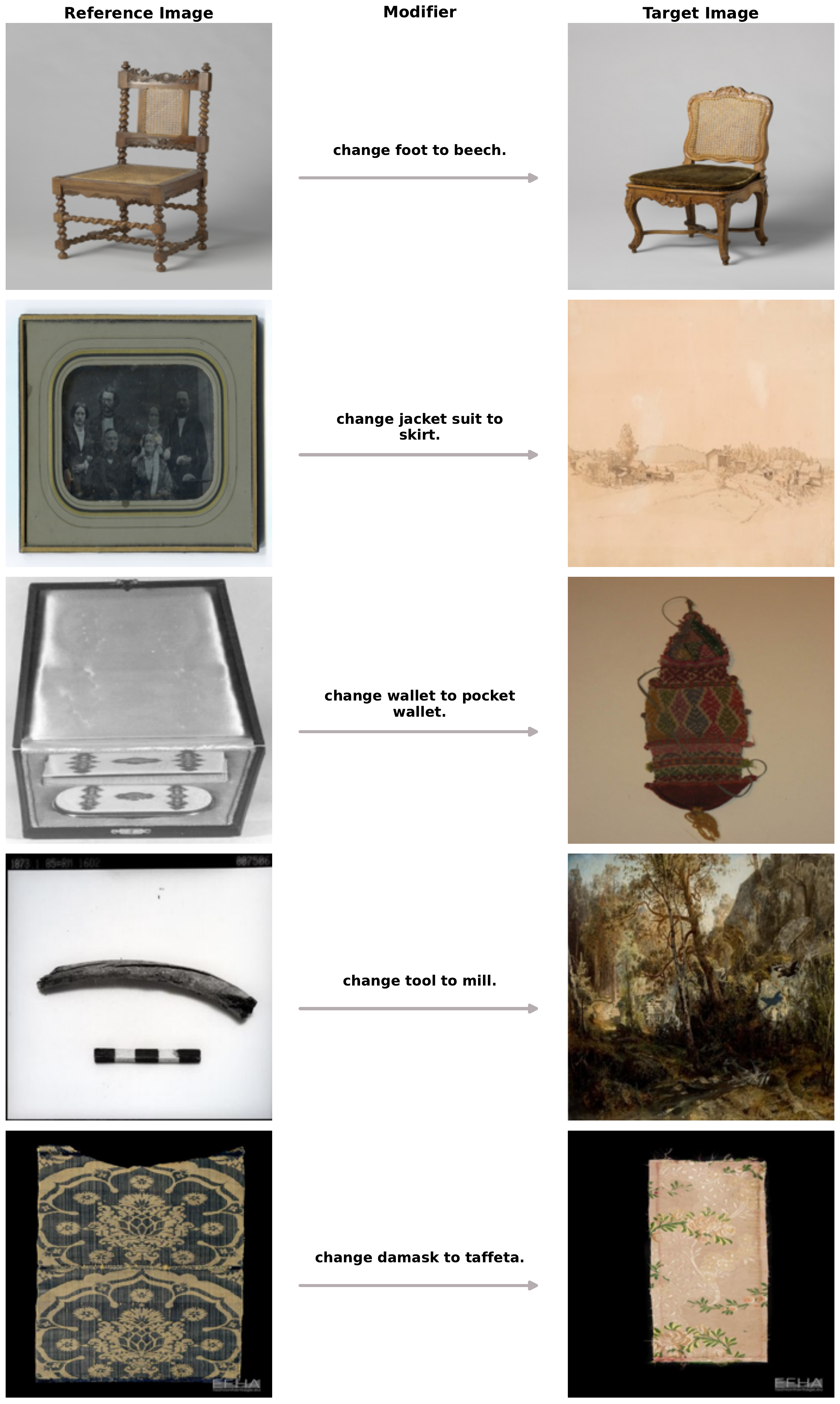}
    \caption{Five randomly selected triplets from the \texttt{test\_id} split of the EUFCC-CIR dataset.
    For queries that have multiple target images, we only show the first target to ensure visual consistency.
    The original EUFCC-CIR dataset contains potentially invalid triplets.
    }
    \label{fig:example_test_id}
\end{figure}

\begin{figure}[!htbp]
    \centering
    \includegraphics[width=0.85\linewidth,keepaspectratio=true]{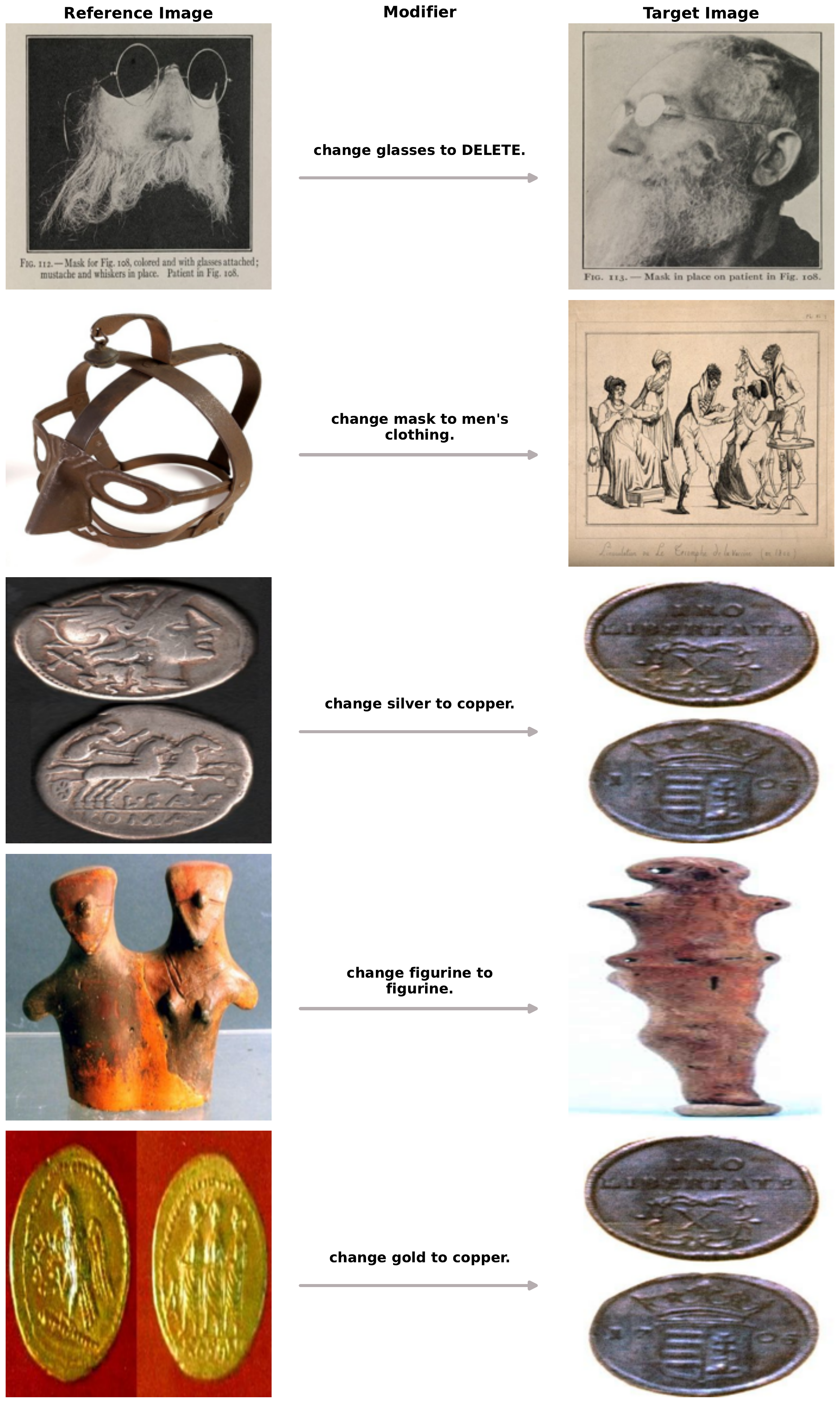}
    \caption{Five randomly selected triplets from the \texttt{test\_ood} split of the EUFCC-CIR dataset.
    For queries that have multiple target images, we only show the first target to ensure visual consistency.
    The original EUFCC-CIR dataset contains potentially invalid triplets (such as the first example).
    }
    \label{fig:example_test_ood}
\end{figure}

Based on \autoref{tab:query_statistics} and \autoref{tab:target_statistics}, 
we use 1,429 queries to search their ground-truth targets from a gallery of 2,363 images for \texttt{test\_id} split, 
while 81 queries are used to search their targets against 22,373 images for \texttt{test\_ood} split.
\autoref{fig:example_test_id} and \autoref{fig:example_test_ood} show examples after data pre-processing for both splits.
For the triplets in \texttt{test\_id}, many samples appear to be invalid or ambiguous, 
since the modifier is misleading (e.g., ``\textit{change wallet to pocket wallet}'') 
or the ground-truth target image does not meet the requirement of the modifier 
(e.g., ``\textit{change tool to mill}''), raising concerns about the quality of the original annotations.
Similar issues also occur in \texttt{test\_ood}.
More (negative) triplet examples from the EUFCC-CIR dataset are provided in \autoref{app:ext_example}.
Since our goal is neither to refine the dataset nor to propose a new benchmark, 
instead we focus on the effectiveness of the proposed method.

\subsection{Models}

For caption generation, we use Qwen2.5-VL-7B-Instruct as the MLLM for text generation.\footnote{\url{https://github.com/ZBXallen/Qwen2.5-VL}}
Qwen2.5-VL-7B-Instruct is an instruction-tuned model based on Qwen-VL, 
and has competitive performance for visual perception and textual understanding.
From our preliminary experiments, we found that Qwen2.5-VL-7B-Instruct works best 
when using $0.9$ for top-$P$, $0.1$ for temperature, $50$ for top-$K$, and a maximum generation length of $128$ tokens.
Following EUFCC-CIR, we use OpenCLIP with ViT-B-16 backbone as the retrieval backbone.\footnote{\url{https://github.com/mlfoundations/open_clip}}
Various OpenCLIP checkpoints are predominantly trained on English-dominant image-text corpora 
and are not explicitly optimized for multilingual retrieval. 
Using OpenCLIP for English text-based retrieval is thus natural.
Note that EUFCC-CIR does not specify the pretraining corpus used for its OpenCLIP checkpoint, 
and its implementation is not publicly available, which complicates direct comparison.
Therefore, we decide to use the OpenCLIP model pretrained by OpenAI.
As a result, our evaluation results cannot be directly compared with those from the original paper.
We also stress that even if the same checkpoint were used as the original paper, 
the results are still not fully comparable, as we have found in \autoref{sec:metadata} 
that missing images and duplicates exist, which causes varying sizes for both queries and image galleries.
We use \texttt{PyTorch} to implement all the experiments on a single NVIDIA A6000 GPU with 48\,GB of memory.

\subsection{Multimodal Large Language Model as Query Reformulator}

\begin{figure}[!htbp]
    \centering
    \begin{subfigure}[t]{0.32\textwidth}
        \centering
        \includegraphics[width=\linewidth]{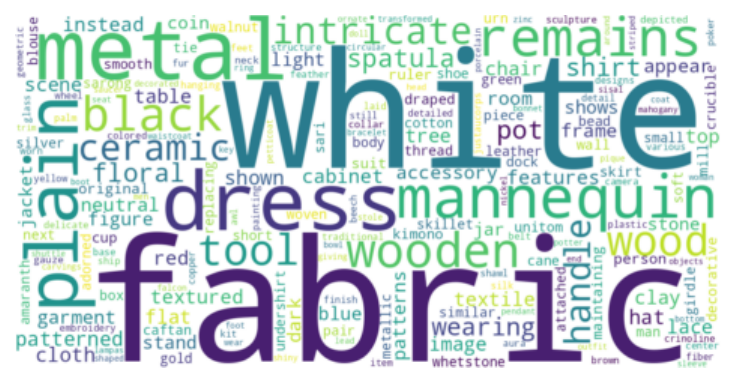}
        \caption{Without metadata.}
        \label{fig:test_id_sub1}
    \end{subfigure}
    \hfill
    \begin{subfigure}[t]{0.32\textwidth}
        \centering
        \includegraphics[width=\linewidth]{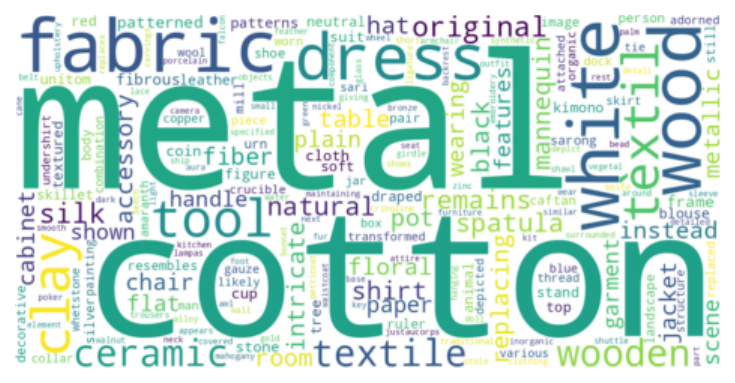}
        \caption{With metadata in Catalan.}
        \label{fig:test_id_sub2}
    \end{subfigure}
    \hfill
    \begin{subfigure}[t]{0.32\textwidth}
        \centering
        \includegraphics[width=\linewidth]{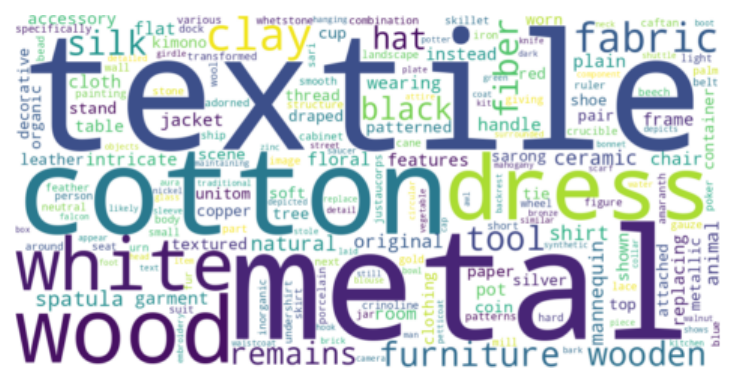}
        \caption{With metadata in English.}
        \label{fig:test_id_sub3}
    \end{subfigure}
    \caption{Word clouds of Qwen-generated descriptions under three metadata configurations on \texttt{test\_id}, using all hierarchical labels when metadata are provided.
    }
    \label{fig:cloud_test_id}
\end{figure}

\begin{figure}[!htbp]
    \centering
    \begin{subfigure}[t]{0.32\textwidth}
        \centering
        \includegraphics[width=\linewidth]{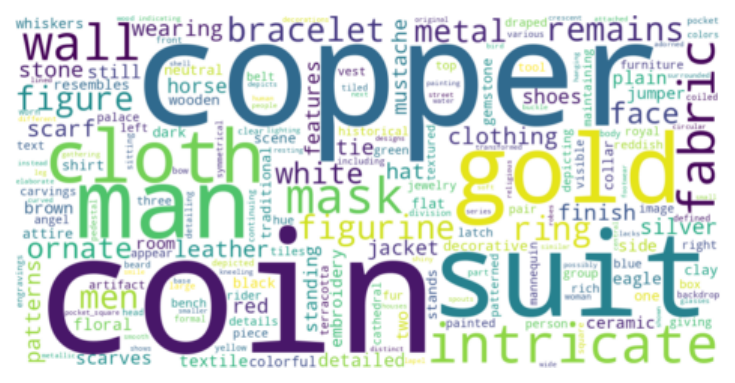}
        \caption{Without metadata.}
        \label{fig:test_ood_sub1}
    \end{subfigure}
    \hfill
    \begin{subfigure}[t]{0.32\textwidth}
        \centering
        \includegraphics[width=\linewidth]{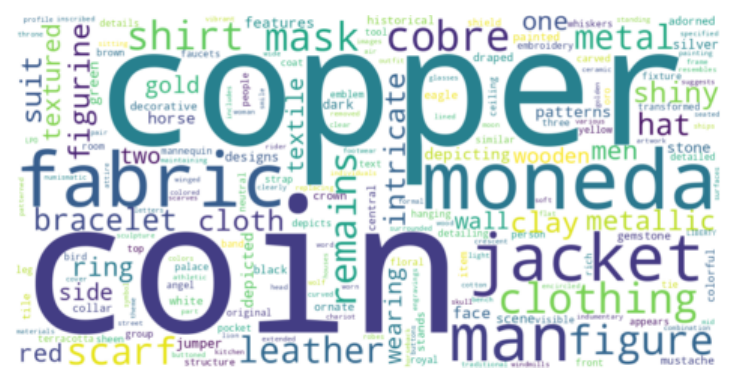}
        \caption{With metadata in Catalan.}
        \label{fig:test_ood_sub2}
    \end{subfigure}
    \hfill
    \begin{subfigure}[t]{0.32\textwidth}
        \centering
        \includegraphics[width=\linewidth]{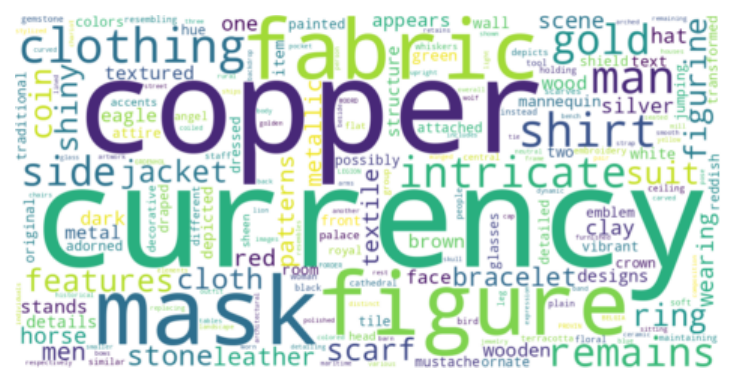}
        \caption{With metadata in English.}
        \label{fig:test_ood_sub3}
    \end{subfigure}
    \caption{Word clouds of Qwen-generated descriptions under three metadata configurations on \texttt{test\_ood}, using all hierarchical labels when metadata are provided.}
    \label{fig:cloud_test_ood}
\end{figure}

To reformulate the composed queries as textual queries, we consider three scenarios:
\begin{itemize}
    \item Generating target descriptions based on both reference images and modifiers 
    without using materials and object types from  metadata (\textbf{w/o metadata});
    \item Generating target descriptions based on both reference images and modifiers 
    with materials and object types in original Catalan from  metadata (\textbf{w/ Catalan});
    \item Generating target descriptions based on both reference images and modifiers 
    with materials and object types in translated English from  metadata (\textbf{w/ English}).
\end{itemize}
Besides investigating language impact on text generation for retrieval tasks, 
we also consider either all hierarchical labels (\textbf{all}) 
or only the first label of the first hierarchy (\textbf{1st}) 
of materials and object types from metadata (see \autoref{sec:metadata}).
We do not investigate the performance of using labels from other hierarchies, 
as the performance should interpolate that of all hierarchical labels and that of the first label of the first hierarchy. 
To translate the Catalan metadata into English, we use the same Qwen2.5-VL-7B-Instruct model.
Specific details of prompts used for both generating descriptions of target images 
and translating metadata into English can be found in \autoref{app:prompts}.
An example of the generated text via Qwen2.5-VL-7B-Instruct is shown below:
\begin{quote}
    \textit{A small figurine is displayed on a flat surface. 
    The figurine is made of clay. \texttt{\{"figurine": "clay"\}}}.
\end{quote}
From the example, the first sentence describes the scene and the second sentence states the materials of the objects.
The objects and their materials are appended at the end of each generated caption.
The structured JSON format of objects and materials is used, 
since, according to preliminary experiments, we found that this information improves the retrieval performance.
Using the generated description to retrieve target images from the gallery 
is more straightforward and interpretable, 
as the intermediate text also permits direct qualitative inspection of the reformulation. 
To inspect model generation quality, we show the word cloud for all three scenarios for \texttt{test\_id} in \autoref{fig:cloud_test_id} and for \texttt{test\_ood} in \autoref{fig:cloud_test_ood}.
We observe that the essential concepts are consistent across the three scenarios, 
especially for \texttt{test\_ood} split (e.g., copper, and coin).
Word clouds of using only the first hierarchical label can be found in \autoref{app:ext_wordcloud}.

After generating textual descriptions, we use OpenCLIP model to encode the generated text as well as the gallery images. 
Based on textual and visual representations, we compute the performance metric, as in \autoref{eq:recall}.
We show the performance of using Qwen-generated descriptions to match the gallery images for both splits in \autoref{tab:results_de_dup}.
In addition, we report the baseline results that do not rely on generated text for image retrieval.
Instead, we use the modifier to retrieve target images via OpenCLIP (\textbf{text only}), 
reference image to retrieve target images (\textbf{image only}), 
and both the modifier and reference image to retrieve target images (\textbf{image+text}).
When using both the reference image and corresponding modifier, 
we add the corresponding image and text representations encoded by OpenCLIP, 
and then use the normalized resulting representations 
to compute cosine similarity with respect to those of gallery images.

\begin{table}[!t]
    \centering
    \setlength{\tabcolsep}{3pt}
    \resizebox{\linewidth}{!}{
    \begin{tabular}{l*{10}{r}}
    \toprule
        &\multicolumn{5}{c}{$\mathrm{Recall}_{\mathtt{test\_id}}$}&\multicolumn{5}{c}{$\mathrm{Recall}_{\mathtt{test\_ood}}$}\\
         \cmidrule(lr){2-6}\cmidrule(lr){7-11}
         &@1&@5&@10&@50&Avg.&@1&@5&@10&@50&Avg.\\
    \midrule
        \textbf{Text only}&1.05&4.67&8.36&25.16&9.81&0.94&1.65&\underline{8.25}&12.09&5.73\\
        \textbf{Image only}&0.00&\underline{8.05}&\underline{14.10}&30.55&13.17&0.00&2.85&6.50&11.96&5.33\\
        \textbf{Image+Text}&0.00&\textbf{8.84}&\textbf{15.58}&\textbf{34.70}&\textbf{14.78}&0.00&3.20&\textbf{8.85}&\textbf{13.96}&\underline{6.50}\\
    \midrule
        \textbf{w/o metadata} & \textbf{1.22\textsubscript{$\pm$0.09}} & 6.63\textsubscript{$\pm$0.24} & 11.09\textsubscript{$\pm$0.44} & 29.72\textsubscript{$\pm$0.28} & 12.17\textsubscript{$\pm$0.24} & 0.69\textsubscript{$\pm$0.00} & 3.31\textsubscript{$\pm$0.32} & 5.05\textsubscript{$\pm$0.81} & 10.57\textsubscript{$\pm$0.73} & 4.91\textsubscript{$\pm$0.10} \\
        \textbf{w/ Catalan (1st)} & \underline{1.13\textsubscript{$\pm$0.03}} & 6.74\textsubscript{$\pm$0.47} & 12.08\textsubscript{$\pm$0.53} & 32.12\textsubscript{$\pm$0.67} & 13.02\textsubscript{$\pm$0.08} & 0.81\textsubscript{$\pm$0.17} & 3.59\textsubscript{$\pm$0.37} & 5.41\textsubscript{$\pm$0.40} & 12.95\textsubscript{$\pm$1.15} & 5.69\textsubscript{$\pm$0.29} \\
        \textbf{w/ Catalan (all)} & 1.08\textsubscript{$\pm$0.19} & 7.25\textsubscript{$\pm$0.09} & 12.07\textsubscript{$\pm$0.17} & 32.19\textsubscript{$\pm$0.50} & 13.15\textsubscript{$\pm$0.16} & 0.96\textsubscript{$\pm$0.35} & 3.91\textsubscript{$\pm$0.94} & 6.43\textsubscript{$\pm$1.86} & \underline{13.51\textsubscript{$\pm$1.15}} & 6.20\textsubscript{$\pm$1.05} \\
        \textbf{w/ English (1st)} & 1.06\textsubscript{$\pm$0.03} & 6.25\textsubscript{$\pm$0.15} & 11.49\textsubscript{$\pm$0.15} & \underline{33.06\textsubscript{$\pm$0.41}} & 12.96\textsubscript{$\pm$0.04} & \textbf{1.95\textsubscript{$\pm$1.09}} & \textbf{5.50\textsubscript{$\pm$0.74}} & 7.16\textsubscript{$\pm$0.57} & 11.50\textsubscript{$\pm$0.39} & \textbf{6.52\textsubscript{$\pm$0.18}} \\
        \textbf{w/ English (all)} & 1.07\textsubscript{$\pm$0.11} & 6.84\textsubscript{$\pm$0.19}& 12.41\textsubscript{$\pm$0.22} & 32.81\textsubscript{$\pm$0.19} & \underline{13.28\textsubscript{$\pm$0.09}} & \underline{1.19\textsubscript{$\pm$0.57}} & \underline{4.94\textsubscript{$\pm$0.74}} & 7.38\textsubscript{$\pm$1.10} & 11.34\textsubscript{$\pm$0.66} & 6.21\textsubscript{$\pm$0.36} \\
    \bottomrule
    \end{tabular}
    }
    \caption{CIR performance across \textit{three} runs using OpenCLIP (ViT-B-16) pretrained by \texttt{OpenAI} as the retrieval models with different strategies for adding information from the metadata.
    Qwen2.5-VL-7B-Instruct is used for text generation.
    Baseline results are deterministic, whereas the performance of MLLM-based query reformulation is reported as the mean and standard deviation across runs.
    The \textbf{best} results are in \textbf{boldface}, while the \underline{second-best} results are \underline{underlined}.
    \textbf{w/o}: without; \textbf{w/}: with;
    \textbf{1st}: using only the first hierarchical label from both materials and object types;
    \textbf{all}: using all hierarchical labels from both materials and object types.
    }
    \label{tab:results_de_dup}
\end{table}

From \autoref{tab:results_de_dup}, we observe that image+text has the best overall performance 
among all three deterministic baselines for both \texttt{test\_id} and \texttt{test\_ood} splits.
For CIR using MLLM-generated descriptions, incorporating all hierarchical labels generally yields higher average retrieval performance than using only the first hierarchical label on the \texttt{test\_id} split, regardless of whether the metadata are provided in Catalan or translated into English. 
In contrast, on the \texttt{test\_ood} split, using only the first hierarchical label outperforms the full hierarchy when English metadata are employed. 
Regarding metadata language, English generally achieves higher average performance than Catalan on \texttt{test\_ood} for the same hierarchical labels, whereas Catalan outperforms English on \texttt{test\_id} when only the first hierarchical label is used.
This suggests that English metadata is better aligned with the MLLM–based retrieval pipeline for out-of-distribution cases.
Moreover, although Recall@1 improves across most scenarios in both splits, its overall performance remains relatively low, highlighting the challenges of reliably retrieving the relevant target as the top-1 result.
Besides the average performance across three runs, we provide the performance of each seed in \autoref{app:results_seed}.

\begin{figure}[!ht]
    \centering
    \includegraphics[width=\linewidth, keepaspectratio=true]{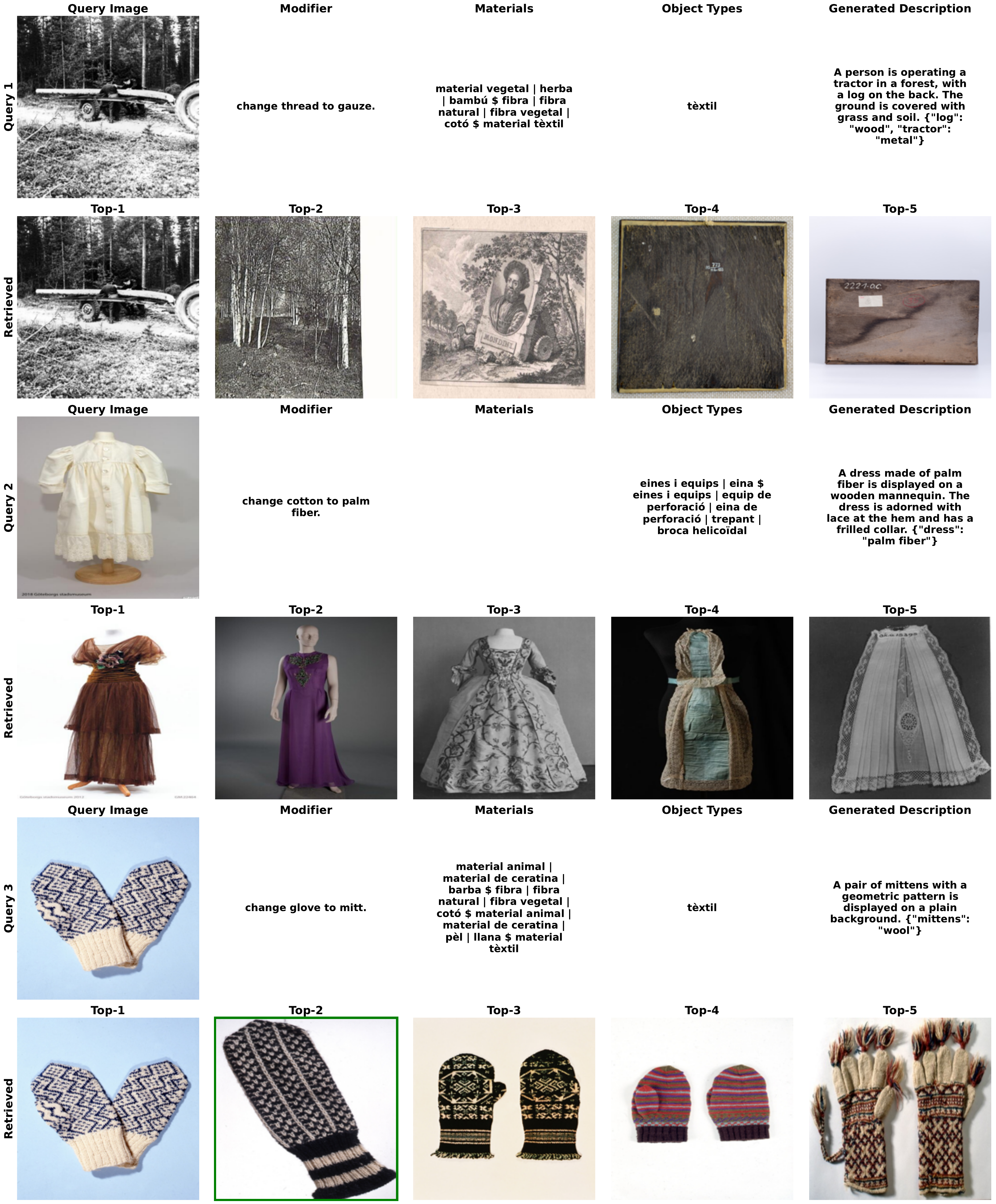}
    \caption{Top five retrieved images for three randomly selected composed queries from \texttt{test\_id} split.
    Retrieved ground-truth targets are highlighted with green boxes.
    All hierarchical labels are used from the metadata.
    }
    \label{fig:retrieval_test_id_examples}
\end{figure}

\begin{figure}[!ht]
    \centering
    \includegraphics[width=\linewidth, keepaspectratio=true]{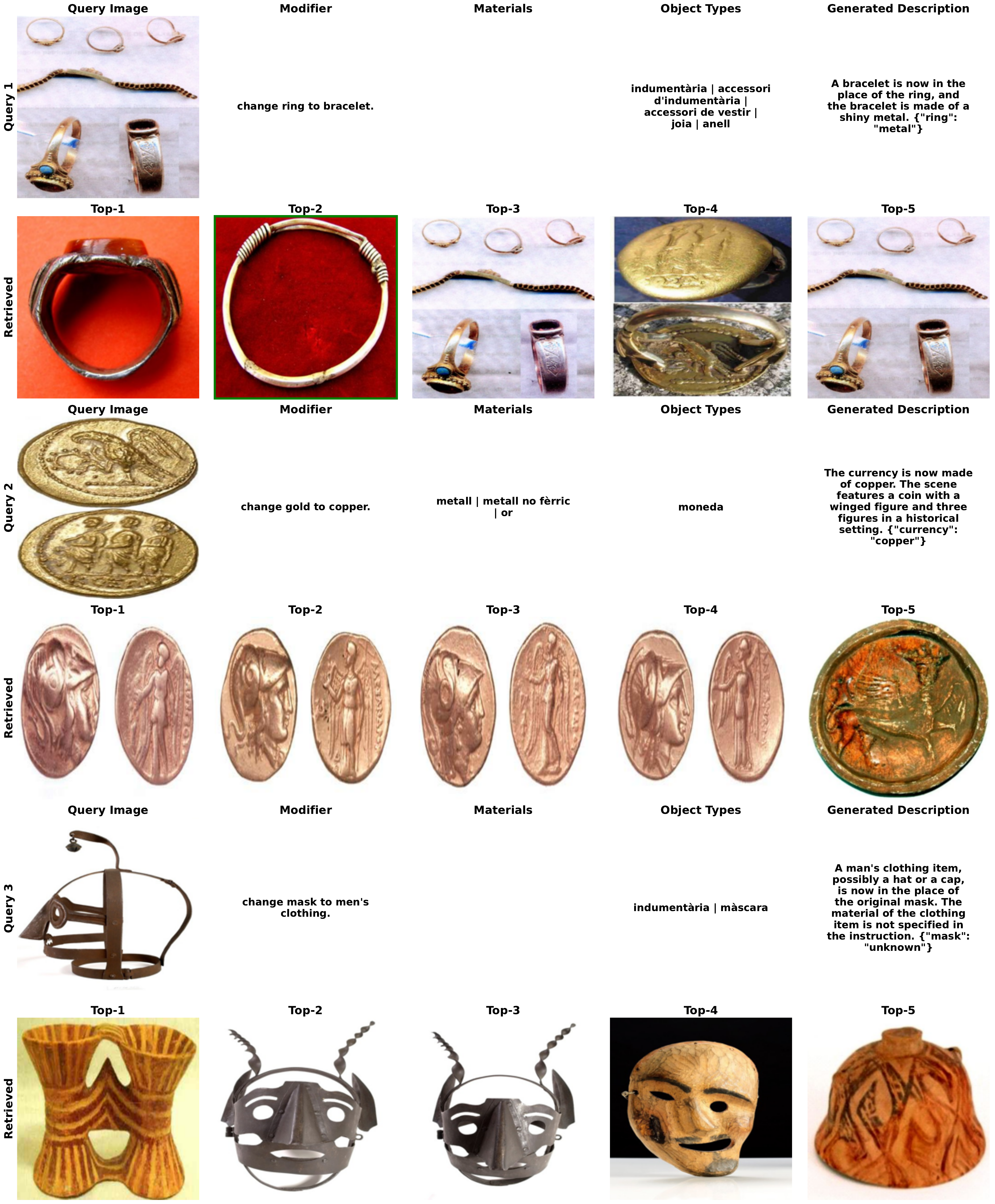}
    \caption{Top five retrieved images for three randomly selected composed queries from \texttt{test\_ood} split.
    Retrieved ground-truth targets are highlighted with green boxes.
    All hierarchical labels are used from the metadata.
    }
    \label{fig:retrieval_test_ood_examples}
\end{figure}

Taken together, 
structured metadata can improve caption-mediated retrieval.
However, the benefits of translation and hierarchical granularity depend on the evaluation split and retrieval metric.
To provide a qualitative illustration of the behavior of our MLLM-based retrieval pipeline, 
we show real retrieval examples from the EUFCC-CIR dataset in \autoref{fig:retrieval_test_id_examples} and \autoref{fig:retrieval_test_ood_examples}.
For brevity, we only show the retrieval examples based on the descriptions generated 
using the translated English metadata with the entire hierarchical labels for its overall better performance.
In \autoref{fig:retrieval_test_id_examples}, we see that the top-1 retrieved image 
greatly matches the generated description for Query 2, 
while top-1 to top-4 retrieved images closely matches the generated descriptions.
In \autoref{fig:retrieval_test_ood_examples}, we also found reasonably retrieved top-4 results for the generated description of Query 2, whereas none of them is the ground-truth according to the original annotation.
Both retrieval examples from two splits indicate the potential annotation problems of the original EUFCC-CIR dataset.

%% file: discussion.tex
\section{Discussion}
\label{sec:discussion}

Our results show that structured metadata generally improves aggregate retrieval performance, 
although the gains vary across data splits and retrieval depths. 
Beyond simply providing metadata, English translation with the entire hierarchical abstraction 
yield performance gains over untranslated with the first hierarchical label (\autoref{tab:results_de_dup}) for both splits. 
This suggests that MLLM-based reformulation benefits from the semantics 
and abstract hierarchy of metadata. 
Accordingly, metadata normalization should be considered an explicit design choice 
when adapting MLLM-based CIR pipelines to specialized domains.

Caption-mediated retrieval is sensitive to prompt formulation. 
Our experiments use a single fixed system prompt 
and generate one textual description per composed query. 
Prior work indicates that prompt choice can affect retrieval~\cite{yang2024ldre, tang2024reasonbeforeretrieve, sun2025cotmr}. 
For example, LDRE ensembles multiple candidate captions, 
while Reason-before-Retrieve and CoTMR introduce structured chain-of-thought reasoning. 
Since we do not perform prompt ablation, the results in \autoref{tab:results_de_dup} 
should be interpreted as specific to the adopted prompting and generation configuration 
rather than as an upper bound on training-free MLLM-based CIR. 

Several limitations further qualify our findings as well. 
First, the EUFCC-CIR dataset contains relatively few queries, 
particularly in \texttt{test\_ood}, where only 88 queries is provided before pre-processing. 
Consequently, estimates on \texttt{test\_ood} have substantially greater sampling variability than those on \texttt{test\_id}, since one or two successful retrievals can noticeably affect Recall.
Second, triplet sample inspection in \autoref{fig:example_test_id} and \autoref{fig:example_test_ood} 
reveals ambiguous or potentially invalid (negative) triplets, 
including underspecified or misleading modifiers, 
and target images that do not clearly satisfy the requested modification. 
Such annotation noise may impose a benchmark ceiling and complicate comparison 
with supervised approaches such as Pic2Word as in EUFCC-CIR. 
Third, retrieval depends directly on MLLM generation fidelity. 
Without CIR-specific verification, hallucinated descriptions propagate into retrieval, 
consistent with known limitations of instruction-tuned vision-language models~\cite{li2023blip2,liu2023llava,dai2023instructblip}.

Moreover, our evaluation is also limited to Qwen2.5-VL-7B-Instruct and OpenCLIP models. 
We therefore cannot determine whether the observed metadata effects 
generalize to other MLLMs, such as DeepSeek~\cite{deepseek2_5} and LLaVA-v1.5~\cite{llava1_5}, 
or to differently pretrained retrieval models. 
This is particularly relevant because OpenCLIP provides multiple independently trained ViT-B-16 checkpoints, 
whereas the original EUFCC-CIR baseline does not specify the checkpoint used. 
Part of the observed performance difference may therefore originate from different pretrained checkpoints rather than retrieval strategy alone. 
Likewise, English translations and hierarchical abstractions 
should be evaluated on other GLAM datasets in future work,
to assess the generalizability of the proposed method.

From a computational humanities perspective, 
the significance of these results extends well beyond retrieval accuracy. 
GLAM metadata often encodes institutionally curated knowledge 
about materials, object types, and their hierarchical relationships, 
and therefore provides a bridge between generic vision-language representations 
and collection-specific conceptual structures. 
Incorporating this information into query reformulation 
enables retrieval to respond not only to visual resemblance 
but also to researcher-specified transformations grounded in cultural heritage terminology. 
Such an interaction model may support exploratory and comparative forms 
of object-based inquiry in which scholars begin from a known artifact 
and investigate how its material, typological, or other catalogued properties vary across a collection.
At the same time, the improvement obtained through English translations 
raises a broader methodological issue for multilingual cultural heritage research: 
optimizing metadata for English-dominant foundation models may improve computational retrieval 
while reducing the linguistic specificity preserved in the original collection.

Future work should therefore examine prompt structure, reasoning strategy, and caption ensembling, following works like LDRE~\cite{yang2024ldre}, Reason-before-Retrieve~\cite{tang2024reasonbeforeretrieve}, and CoTMR~\cite{sun2025cotmr}. 
Comparisons across MLLM backbones and OpenCLIP scales and pretraining corpora 
would help disentangle metadata effects from model-specific behavior. 
Evaluating NLLB-CLIP~\cite{visheratin2023nllbclip} on the original Catalan metadata 
would additionally test whether the observed language effect 
is specific to English-centric CLIP models 
or reflects broader limitations in representing 
comparatively lower-resource languages such as Catalan. 
Finally, extending the current uni-directional pipeline 
to bi-directional pseudo-fusion or diffusion-based query conversion~\cite{pefuse}, 
together with human evaluation of generated texts and systematic filtering of ambiguous triplets, 
could better separate retrieval-model limitations from benchmark noise.

%% file: conclusion.tex
\section{Conclusion}
\label{sec:conclusion}

We have employed an MLLM-based pipeline to transform composed queries into unified and interpretable textual queries, 
enabling existing retrieval models to be directly applied to CIR tasks without additional model training or task-specific fine-tuning. 
This training-free setting is particularly suitable for digital humanities research, 
where computational resources and annotated data are often limited.
Through experiments on the EUFCC-CIR dataset, 
we systematically investigated how different levels of metadata granularity affect CIR performance. 
We further examined whether translating Catalan metadata into English in the prompts improves retrieval effectiveness 
when using textual descriptions generated by multilingual MLLMs.
In contrast to the evaluation reported in previous work, 
our experiments establish reproducible and comparable baselines 
that can support future research on CIR for cultural heritage collections. 
We also identified and discussed several notable limitations of the EUFCC-CIR dataset 
that may affect retrieval evaluation and should be considered in subsequent studies.
More broadly, this work demonstrates a new approach to exploring connections 
among historical visual assets through researcher-specified modifications to a specific image. 
By converting such modifications into interpretable textual queries, 
our proposed framework provides a controllable and transparent means of navigating digital heritage collections, 
opening new possibilities for computational inquiry in  Computational Humanities.

%% file: acks.tex
\section*{Acknowledgments}

Research supported by the PRIDE program of the Luxembourg National Research Fund 
through the Doctoral Training Unit ``Deep Data Science of Digital History'' (PRIDE21/16758026/D4H).

%% file: prompts.tex
\section{Prompts}
\label{app:prompts}

We provide the prompts we used for caption generation using MLLMs without relying on material and object type information as follows:
\cbox{
You are an expert in visual understanding and reasoning for composed image retrieval.

Given a reference image and a modification instruction, imagine the scene that would result after applying the instruction to the reference image.

Follow the steps below:

1. Identify the visually important objects, and their attributes in the reference image.

2. Apply the requested modification exactly to the target object. Replace any original detail that conflicts with the modification.

3. Preserve all relevant details from the reference image that are not changed by the instruction.

4. Make the modified content explicit, especially changes involving objects and materials.

5. Do not mention the reference image, the modification instruction, or the editing process.

6. Do not describe both the original and modified states.

7. Do not add details that are not visible or reasonably implied.

8. Output two to three simple, concise, coherent, and visually descriptive English sentences for the resulting scene. 

9. Append the object and material at the end of the description in JSON format using \{``object": ``material"\}, e.g., \{``chair": ``wood"\}.

For example, if the reference image shows: ``a ceramic on a wooden table in a kitchen" and the instruction is ``change ceramic to brick", then return only: ``a brick on a wooden table. The table is in a kitchen full of furniture. \{``table": ``wooden", ``brick": ``concrete"\}".

Modification: \texttt{\{\textcolor{ForestGreen}{modifier}\}}

Now give the final caption in two to three short sentences.
}

If complementary information is used for caption generation, we additionally add the following after the modifier in the previous prompt:
\cbox{
Additionally, extra information of objects and materials is provided in Catalan language.

The given object: ``\texttt{\{\textcolor{ForestGreen}{ObjectTypes\_1}\}}" (in Catalan) is made of material: ``\texttt{\{\textcolor{ForestGreen}{Materials\_1}\}}" (in Catalan).

Take into account the information when generating the final description of target images.
}

When translating `materials\_1' and `ObjectTypes\_1' in Catalan into English via Qwen2.5-VL-7B-Instruct, replace the field of Catalan text with either of the information:
\cbox{
You are an expert in language understanding and translation.

Given a Catalan text, you should translate it into English while preserving the original meaning.

The data structure is delineated by '\$' (dollar symbol), while the hierarchical structure is delineated by '|' (pipe symbol, or vertical bar).

Follow the same data structure and hierarchical structure, while preserving the original meaning.

If the information is not available, you should only return '\texttt{\textbackslash n}'.

Avoid adding any non-existent information.

Output only the translated text in English.

Here is the Catalan text: ``\texttt{\{\textcolor{ForestGreen}{Catalan text}\}}"

Now give only the translation in English.
}

%% file: ext_wordcloud.tex
\section{Word Cloud of Generated Descriptions with the First Hierarchical Label}
\label{app:ext_wordcloud}

\begin{figure}[!htbp]
    \centering
    \begin{subfigure}[t]{0.45\textwidth}
        \centering
        \includegraphics[width=\linewidth]{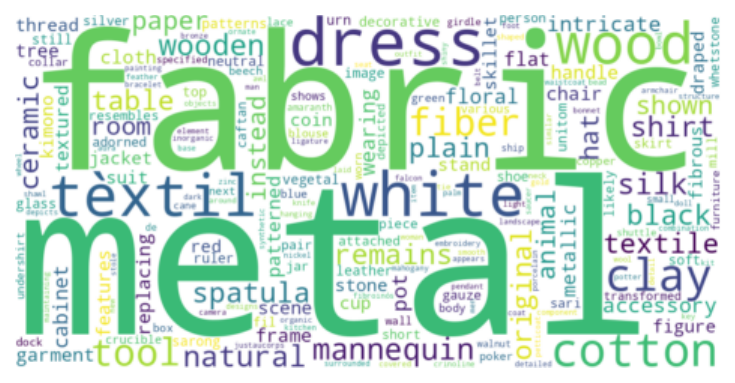}
        \caption{With metadata in Catalan.}
        \label{fig:test_id_1st_ca}
    \end{subfigure}
    \hfill
    \begin{subfigure}[t]{0.45\textwidth}
        \centering
        \includegraphics[width=\linewidth]{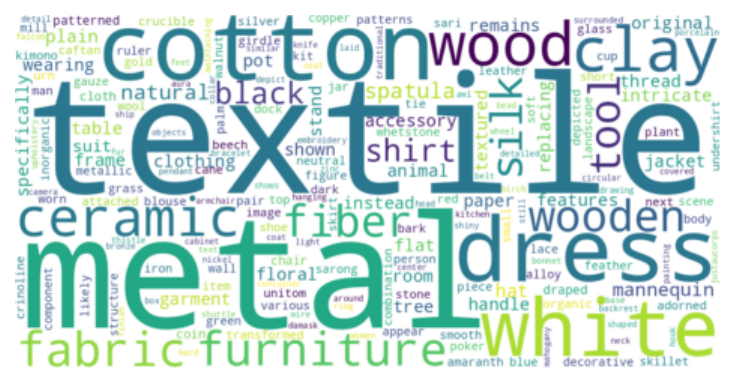}
        \caption{With metadata in English.}
        \label{fig:test_id_1st_en}
    \end{subfigure}
    \caption{Word cloud of Qwen-generated descriptions using the first hierarchical label from both materials and object types on the \texttt{test\_id} split.}
    \label{fig:cloud_test_id_1st}
\end{figure}

\begin{figure}[!htbp]
    \centering
    \begin{subfigure}[t]{0.45\textwidth}
        \centering
        \includegraphics[width=\linewidth]{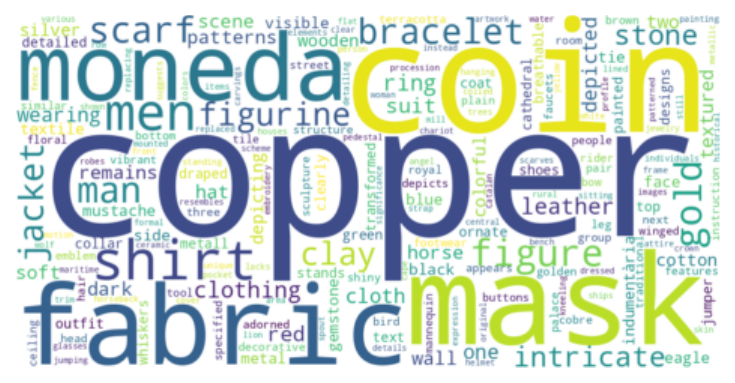}
        \caption{With metadata in Catalan.}
        \label{fig:test_ood_1st_ca}
    \end{subfigure}
    \hfill
    \begin{subfigure}[t]{0.45\textwidth}
        \centering
        \includegraphics[width=\linewidth]{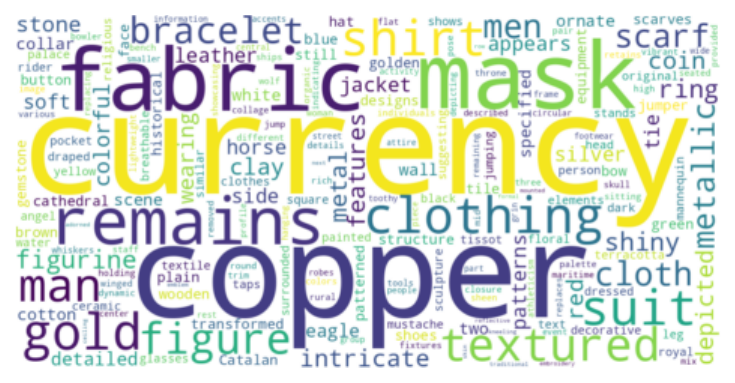}
        \caption{With metadata in English.}
        \label{fig:test_ood_1st_en}
    \end{subfigure}
    \caption{Word cloud of Qwen-generated descriptions using the first hierarchical label from both materials and object types on the \texttt{test\_ood} split.}
    \label{fig:cloud_test_ood_1st}
\end{figure}

We show the word cloud of using only the information from the first hierarchy of materials and object types for \texttt{test\_id} in \autoref{fig:cloud_test_id_1st} and \texttt{test\_ood} in \autoref{fig:cloud_test_ood_1st}.

%% file: ext_examples.tex
\section{Complementary Examples from EUFCC-CIR Dataset}
\label{app:ext_example}

\begin{figure}[!htbp]
    \centering
    \includegraphics[width=0.85\linewidth, keepaspectratio=true]{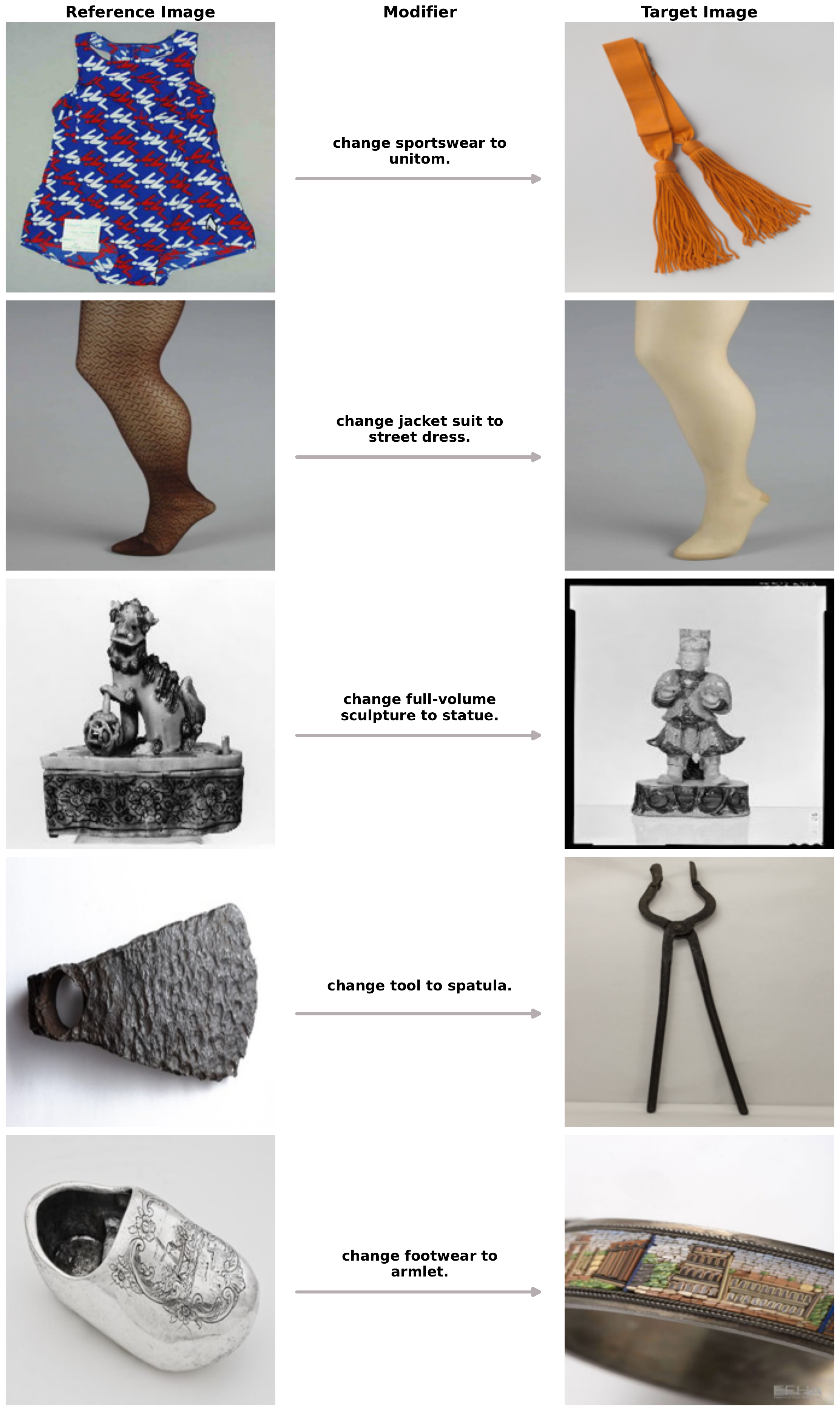}
    \caption{Five triplet samples from \texttt{test\_id}.}
    \label{fig:ext_id_0}
\end{figure}

\begin{figure}[!htbp]
    \centering
    \includegraphics[width=0.85\linewidth, keepaspectratio=true]{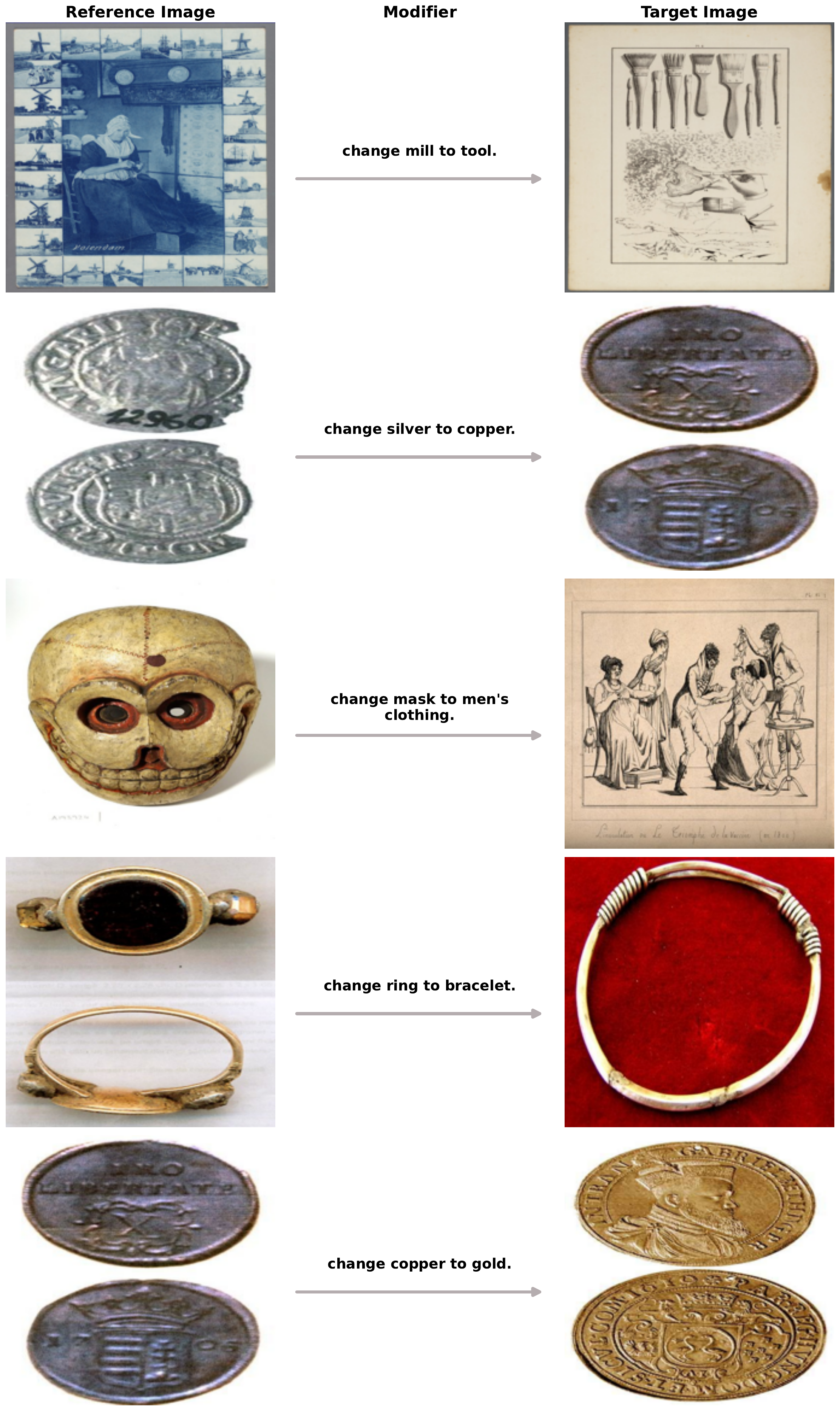}
    \caption{Five triplet samples from \texttt{test\_ood}.}
    \label{fig:ext_ood_10}
\end{figure}

Here we show 5 more triplet examples from \texttt{test\_id} split in \autoref{fig:ext_id_0} and \texttt{test\_ood} split in \autoref{fig:ext_ood_10}, respectively.

%% file: results_by_seed.tex
\section{Results for Different Runs}
\label{app:results_seed}

We report the performance of each seed in \autoref{tab:seed-42}, \autoref{tab:seed-43}, and \autoref{tab:seed-44}, respectively. Results of deterministic baselines are in \autoref{tab:results_de_dup}.

\begin{table}[!ht]
\centering
\setlength{\tabcolsep}{3pt}
\begin{tabular}{lrrrrrrrrrr}
\toprule
     & \multicolumn{5}{c}{$\mathrm{Recall}_{\mathtt{test\_id}}$} & \multicolumn{5}{c}{$\mathrm{Recall}_{\mathtt{test\_ood}}$} \\
    \cmidrule(lr){2-6}\cmidrule(lr){7-11}
     & @1 & @5 & @10 & @50 & Avg. & @1 & @5 & @10 & @50 & Avg. \\
\midrule
    \textbf{w/o metadata} & $1.13$ & $6.55$ & $10.78$ & $29.49$ & $11.99$ & $0.69$ & $3.09$ & $4.65$ & $11.01$ & $4.86$ \\
    \textbf{w/ Catalan (1st)} & $1.15$ & $6.32$ & $11.56$ & $32.70$ & $12.93$ & $\underline{0.94}$ & $3.20$ & $5.19$ & $\boldsymbol{13.48}$ & $5.70$ \\
    \textbf{w/ Catalan (all)} & $\boldsymbol{1.20}$ & $\boldsymbol{7.34}$ & $\underline{11.92}$ & $32.76$ & $\underline{13.31}$ & $\underline{0.94}$ & $3.54$ & $6.60$ & $\underline{13.10}$ & $\underline{6.05}$ \\
    \textbf{w/ English (1st)} & $1.03$ & $6.11$ & $11.39$ & $\boldsymbol{33.51}$ & $13.01$ & $\boldsymbol{2.58}$ & $\boldsymbol{4.66}$ & $\underline{7.25}$ & $11.05$ & $\boldsymbol{6.38}$ \\
    \textbf{w/ English (all)} & $\underline{1.18}$ & $\underline{6.62}$ & $\boldsymbol{12.65}$ & $\underline{33.02}$ & $\boldsymbol{13.37}$ & $0.86$ & $\underline{4.20}$ & $\boldsymbol{7.96}$ & $10.58$ & $5.90$ \\
\bottomrule
\end{tabular}%
\caption{CIR performance for seed 42.}
\label{tab:seed-42}
\end{table}

\begin{table}[!ht]
\centering
\setlength{\tabcolsep}{3pt}
\begin{tabular}{lrrrrrrrrrr}
\toprule
 & \multicolumn{5}{c}{$\mathrm{Recall}_{\mathtt{test\_id}}$} & \multicolumn{5}{c}{$\mathrm{Recall}_{\mathtt{test\_ood}}$} \\
\cmidrule(lr){2-6}\cmidrule(lr){7-11}
 & @1 & @5 & @10 & @50 & Avg. & @1 & @5 & @10 & @50 & Avg. \\
\midrule
\textbf{w/o metadata} & $\boldsymbol{1.22}$ & $6.90$ & $11.60$ & $30.03$ & $12.44$ & $0.69$ & $3.17$ & $4.52$ & $10.97$ & $4.84$ \\
\textbf{w/ Catalan (1st)} & $1.09$ & $\boldsymbol{7.25}$ & $\boldsymbol{12.61}$ & $31.38$ & $13.08$ & $0.86$ & $3.93$ & $5.18$ & $11.63$ & $5.40$ \\
\textbf{w/ Catalan (all)} & $\underline{1.19}$ & $\underline{7.16}$ & $\underline{12.25}$ & $31.96$ & $\underline{13.14}$ & $0.62$ & $3.22$ & $4.50$ & $\boldsymbol{12.62}$ & $5.24$ \\
\textbf{w/ English (1st)} & $1.09$ & $6.24$ & $11.66$ & $\boldsymbol{32.72}$ & $12.93$ & $\boldsymbol{2.58}$ & $\boldsymbol{6.04}$ & $\boldsymbol{6.55}$ & $\underline{11.77}$ & $\boldsymbol{6.73}$ \\
\textbf{w/ English (all)} & $0.96$ & $6.90$ & $12.22$ & $\underline{32.66}$ & $\boldsymbol{13.19}$ & $\underline{1.85}$ & $\underline{4.94}$ & $\underline{6.11}$ & $11.66$ & $\underline{6.14}$ \\
\bottomrule
\end{tabular}%
\caption{CIR performance for seed 43.}
\label{tab:seed-43}
\end{table}

\begin{table}[!ht]
\centering
\setlength{\tabcolsep}{3pt}
\begin{tabular}{lrrrrrrrrrr}
\toprule
 & \multicolumn{5}{c}{$\mathrm{Recall}_{\mathtt{test\_id}}$} & \multicolumn{5}{c}{$\mathrm{Recall}_{\mathtt{test\_ood}}$} \\
\cmidrule(lr){2-6}\cmidrule(lr){7-11}
 & @1 & @5 & @10 & @50 & Avg. & @1 & @5 & @10 & @50 & Avg. \\
\midrule
\textbf{w/o metadata} & $\boldsymbol{1.30}$ & $6.45$ & $10.90$ & $29.65$ & $12.08$ & $0.69$ & $3.68$ & $5.98$ & $9.73$ & $5.02$ \\
\textbf{w/ Catalan (1st)} & $\underline{1.15}$ & $6.65$ & $\underline{12.07}$ & $32.28$ & $\underline{13.04}$ & $0.62$ & $3.64$ & $5.87$ & $\underline{13.74}$ & $5.97$ \\
\textbf{w/ Catalan (all)} & $0.86$ & $\boldsymbol{7.24}$ & $12.04$ & $31.85$ & $13.00$ & $\boldsymbol{1.31}$ & $4.98$ & $\boldsymbol{8.20}$ & $\boldsymbol{14.80}$ & $\boldsymbol{7.32}$ \\
\textbf{w/ English (1st)} & $1.05$ & $6.40$ & $11.41$ & $\boldsymbol{32.94}$ & $12.95$ & $0.69$ & $\boldsymbol{5.80}$ & $7.67$ & $11.69$ & $6.46$ \\
\textbf{w/ English (all)} & $1.06$ & $\underline{6.99}$ & $\boldsymbol{12.35}$ & $\underline{32.76}$ & $\boldsymbol{13.29}$ & $\underline{0.86}$ & $\underline{5.68}$ & $\underline{8.07}$ & $11.77$ & $\underline{6.60}$ \\
\bottomrule
\end{tabular}%
\caption{CIR performance for seed 44.}
\label{tab:seed-44}
\end{table}